\documentclass[journal]{IEEEtran}
\usepackage{amsthm}
\newtheorem{harpdefinition}{Definition}

\IEEEoverridecommandlockouts

\usepackage{cite}
\usepackage{amsmath,amssymb,amsfonts}
\usepackage{amsthm}

\usepackage{graphicx}
\usepackage{textcomp}
\usepackage{subcaption}
\usepackage[dvipsnames]{xcolor}   
\usepackage{multirow}
\usepackage[linesnumbered,ruled,vlined]{algorithm2e} 
\usepackage{longtable}
\usepackage{textcomp}
\usepackage{subcaption}
\usepackage{graphicx}
\usepackage{tabularx}
\usepackage[most]{tcolorbox}
\usepackage{colortbl}
\usepackage{threeparttable}
\usepackage{multirow}
\usepackage{dblfloatfix} 
\usepackage{amsmath}
\usepackage{listings}
\usepackage{cleveref}
\usepackage[absolute]{textpos}
\usepackage{ragged2e}
\usepackage{placeins}
\usepackage{blindtext}
\usepackage{xparse}
\usepackage{dialogue}

\usepackage{booktabs}       
\usepackage{array}          
\usepackage{amsmath}        
\usepackage{pifont}

\def\BibTeX{{\rm B\kern-.05em{\sc i\kern-.025em b}\kern-.08em
    T\kern-.1667em\lower.7ex\hbox{E}\kern-.125emX}}

\usepackage{pifont}

\newcommand{\STAR}{\texttt{HARP}}

\newcommand{\STARL}{\texttt{HARP-{L}}}

\newcommand{\bstars}{\textsuperscript{$\bigstar$}}

\newcommand{\blzs}{\textsuperscript{$\blacklozenge$}}
\newcommand{\btrs}{\textsuperscript{$\blacktriangle$}}
\newcommand{\btds}{\textsuperscript{$\blacktriangledown$}}

\begin{document}

\title{
HARP: Rethinking ATPG-Augmented On-Chip Random Patterns to Enhance Test Efficiency
}

\author{
\IEEEauthorblockN{Md Rezoan Ferdous, Aritra Dasgupta, Sudipta Paria, and Swarup Bhunia\\
\IEEEauthorblockA{Department of Electrical and Computer Engineering, University of Florida, Gainesville, FL, USA\\
\{mdrezoan.ferdous, aritradasgupta, sudiptaparia\}ufl.edu, swarup@ece.ufl.edu}
}
}

\maketitle

\begin{abstract}
Increasing design complexity, coupled with the emerging trend of chiplet-based heterogeneous 3D integration, necessitates substantial improvements in test efficiency in terms of the number of ATPG patterns and/or test cycles. While test cost has been a major driver behind this, 3D integration with high I/O density may also benefit from reduced  external pattern application. In this paper, we present \STAR, a hybrid test generation framework that addresses the above issue by using ATPG-augmented on-chip random patterns to achieve a significant reduction in ATPG pattern count as well as overall test cycles at equivalent fault coverage compared to the same hybrid flow with fully pseudo-random patterns. Each pattern takes its primary-input bits from ATPG and its state bits from an on-chip pseudo-random number generator (PRNG), and is applied without a per-pattern scan load or unload. We show that the insertion of appropriate Design-for-Test (DFT) logic, e.g., test points, can further enhance test efficiency. We specifically note that DFT-enabled ATPG-augmented random patterns alone can provide considerably high structural coverage (avg. $\sim$89\%), leaving a small subset of random-resistant faults to be covered by structural ATPG. We have implemented \STAR~as a standalone tool integrated into a commercial test automation tool flow. Experimental analysis on open-source benchmarks, including four AI accelerators, shows promising results with 33\% improvement on average in ATPG test patterns and an average of 27\% reduction in test cycles. 
\end{abstract}


\section{Introduction}

The continuous growth in design complexity, driven by advanced technology scaling and heterogeneous integration, has significantly increased the cost and time associated with manufacturing test. Structural testing methodologies based on Automatic Test Pattern Generation (ATPG)  remain the industry standard for achieving high fault coverage; however, they often require a large number of deterministic patterns, resulting in excessive test cycles and growing computational overhead. As design sizes scale to millions of gates, ATPG-based test generation becomes a major bottleneck in both test application time and overall test cost.
To address these challenges, on-chip test techniques such as Built-In Self-Test (BIST) have been widely explored \cite{741662}. These approaches leverage pseudo-random pattern generation to enable faster test application and reduce dependence on external testers. However, purely random testing suffers from limited effectiveness in detecting random-pattern-resistant faults, leading to incomplete fault coverage. Design-for-Testability (DFT) techniques, particularly test point insertion (TPI), have been introduced to improve controllability and observability of internal nodes, thereby enhancing fault detection capability \cite{ml_tpi_4}. While effective, TPI introduces additional area and routing overhead, but benefits saturate beyond a certain point.

\begin{figure*}[!htbp]
\centering

%------------------------------------------------
% (a) Existing hybrid testing approach
%------------------------------------------------
\subfloat[Existing hybrid testing approach.]{
    \includegraphics[width=0.6\textwidth]
    {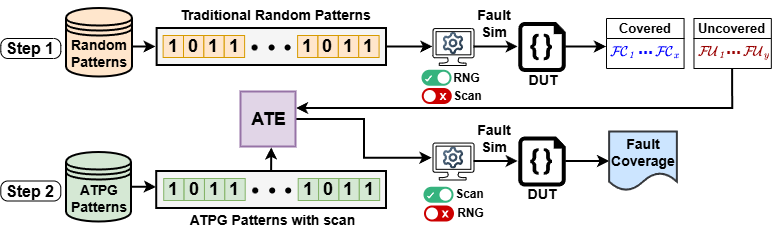}
    \label{fig:compare_1}
}
\vspace{1em}
%------------------------------------------------
% (b) Proposed STAR approach
%------------------------------------------------
\subfloat[Proposed \STAR~approach.]{
    \includegraphics[width=0.6\textwidth]
    {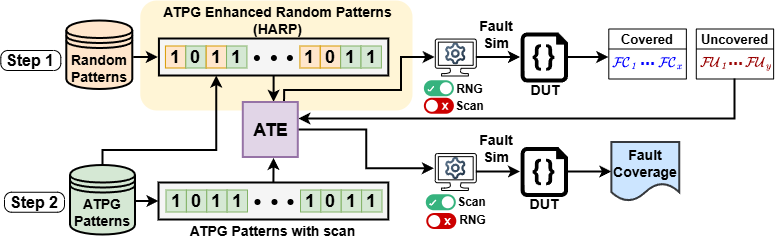}
    \label{fig:compare_2}
}

\vspace{1em}

%------------------------------------------------
% (c) Comparison table as a subfigure
%------------------------------------------------
\subfloat[Comparison of pattern-generation and observation characteristics in HARP and related schemes.]{
\begin{minipage}{0.98\textwidth}
\centering
\footnotesize
\setlength{\tabcolsep}{4pt}

\begin{tabular}{@{}>{\raggedright\arraybackslash}p{3.1cm}|>{\raggedright\arraybackslash}p{2.3cm}|>{\raggedright\arraybackslash}p{3.0cm}|>{\raggedright\arraybackslash}p{2.3cm}|>{\raggedright\arraybackslash}p{3.1cm}|>{\raggedright\arraybackslash}p{1.9cm}@{}}
\toprule
\textbf{Scheme} & \textbf{PI source} & \textbf{FF (state) source }& \textbf{Shifting per pattern\textsuperscript{*}} & \textbf{Observation during the random phase} & \textbf{Test Completion} \\
\midrule

Test-per-scan LBIST with TP~\cite{hetherington1999lbist}
& Held or pseudo-random
& Pseudo-random (PRPG and phase shifter)
& Full chain load
& Scan-out into a MISR
& ATPG, through scan \\ \hline

Reseeding and bit-fixing BIST~\cite{hellebrand1992reseeding,touba1996altering}
& Held or pseudo-random
& Pseudo-random, with embedded deterministic cubes
& Full chain load
& Scan-out into a MISR
& Encoded in seeds or fixing logic \\ \hline

Star test (STAR-ATPG, STARBIST)~\cite{tsai2000startest}
& Deterministic center, bits randomly flipped
& Deterministic center, bits randomly flipped
& Full chain load
& Scan-out
& ATPG \\ \hline

Test-per-clock BIST (BILBO)~\cite{konemann1979bilbo}
& Pseudo-random
& Pseudo-random or response-derived, from reconfigured registers
& None
& Signature register, every clock
& None \\ \hline

Capture-per-cycle test points~\cite{moghaddam2019capture}
& Not addressed
& Pseudo-random or deterministic, shifted in
& One shift per pattern
& Test-point chains, every clock
& -- \\ \hline

Random access scan~\cite{ando1980ras}
& ATPG
& ATPG, one addressed write per changed FF
& None
& Addressed reads
& -- \\ 

\midrule

\textbf{\STAR~(this work)}
& \textbf{ATPG, from the tester}
& \textbf{Pseudo-random (scan FFs reused as a seeded LFSR)}
& \textbf{None}
& \textbf{POs and XOR-ed test points, at the tester}
& \textbf{Full-scan ATPG} \\

\bottomrule
\end{tabular}
\parbox{\textwidth}{\vspace{0.05cm}\footnotesize

}
\end{minipage}
\label{fig:compare_3}
}
\caption{Overview of our proposed \STAR~approach and its comparison with existing hybrid testing approaches that combine random patterns with ATPG-generated patterns.}
\label{fig:compare}
\end{figure*}

Hybrid test generation techniques that combine pseudo-random patterns with deterministic ATPG patterns have shown considerable promise in balancing test quality and efficiency \cite{1291587}. These methods reduce the size of test sets by compressing patterns using schemes such as LFSR (Linear Feedback Shift Register) reseeding or XOR-based compression, thereby lowering both test time and tester memory requirements. In a typical flow, pseudo-random patterns are first applied to quickly detect easy-to-detect faults, while deterministic ATPG patterns are then used to target the remaining random-resistant faults and thus reduce the overall pattern count. However, despite these advances, a substantial number of ATPG patterns is still required to detect random-resistant faults, leading to very high test cost. Moreover, the potential of on-chip random patterns whose PI bits come from ATPG to further decrease the number of required ATPG patterns has not been fully exploited, especially when combined with judicious use of scan and targeted DFT enhancements.

In this paper, we propose \STAR{}, an efficient test generation framework that applies ATPG-augmented random patterns, whose PI bits come from ATPG and whose state bits come from an on-chip PRNG, to reduce the number of test cycles and ATPG patterns. \STAR~incorporates test point insertion to maximize the observability of low-observable nets, which maximizes the fault coverage of hybrid random patterns (ATPG-augmented random patterns), and leverages ATPG to cover the remaining faults. The state bits of the ATPG augmented random patterns come from an on-chip pseudo-random number generator (PRNG) that reuses the existing scan flip-flops as an LFSR.
We also propose a lightweight variant, \STARL, which omits test point insertion to minimize the overhead, resulting in less \% reduction than \STAR{} but still outperforms the same hybrid flow with fully pseudo-random patterns. Both \STAR~and~\STARL~can be seamlessly integrated with commercial toolflow for improving test efficiency. Fig. \ref{fig:compare_2} illustrates the generic high-level overview of the proposed hybrid test generation approach using \STAR. This paper makes the following major contributions:

\begin{itemize}
    \item We present \STAR{}, a hybrid test generation framework that combines ATPG-augmented on-chip random patterns, whose PI bits come from ATPG and whose state bits come from an on-chip PRNG, with full-scan ATPG patterns for the remaining faults, choosing the length of the random phase that gives the fewest total test cycles. 
    \item We extend the proposed hybrid approach to create \STAR~that leverages low-cost DFT in the form of observable test points (XOR-ed to accommodate multiple TPs) at strategic points to further improve the test efficiency compared to the same hybrid flow with fully pseudo-random patterns.  
    \item We have implemented \STAR~as a standalone tool, integrated it into a commercial test automation flow, and evaluated \STAR~and \STARL~on fifteen designs of varying sizes, eleven open-source benchmarks and four AI accelerators. 
    
\end{itemize}

\section{Background}

Fig.~\ref{fig:compare_3} presents a tabular representation where each scheme takes the bits of a pattern from and what each pattern costs. Test-per-scan LBIST~\cite{hetherington1999lbist} and its mixed-mode variants~\cite{hellebrand1992reseeding,touba1996altering} generate the state on chip but deliver it through the scan chains, so every pattern costs a full chain load, and determinism enters through seeds or fixed bits rather than through the PIs. Star test~\cite{tsai2000startest} is the closest hybrid test generation  approach, it derives random child patterns from deterministic center patterns, either in a test generator or on chip by flipping center bits during scan-in. Each child is still delivered through scan. Test-per-clock BIST and the circular self-test path apply a new pattern every clock without shifting, but their stimuli are entirely pseudo-random or response-derived, with no deterministic part and no top-up. Capture-per-cycle test points~\cite{moghaddam2019capture} and deterministic test-per-clock overlap shifting with capture, but they still deliver the state through the scan chains and do not use the PIs. Random access scan~\cite{ando1980ras} avoids serial shifting but writes deterministic state values one addressed FF at a time.

\STAR~ combines four properties that, to our knowledge, no prior scheme combines: (i)~deterministic PI values from ATPG, applied by the tester; (ii)~a new pseudo-random state from a seeded on-chip generator in every clock; (iii)~observation at the POs and XOR-ed test points in the same clock, without shifting; and (iv)~full-scan ATPG only for the faults left undetected. In star-test terms, \STAR's PI bits are a center that is never flipped, its state bits are flipped with probability~1/2, and each child costs one clock instead of a scan load.

We do not claim the order of the two phases, pseudo-random patterns followed by a deterministic top-up, which is standard in hybrid flows~\cite{hetherington1999lbist}, nor test-point insertion itself, we select the observation points with the testability analysis of a commercial tool. The contribution is the ATPG-augmented random pattern (Definition~\ref{def:aerp}), the hardware and flow that apply it one per clock without shifting, and the analysis that sets the length of the random phase.
\begin{harpdefinition}[ATPG-augmented random pattern]\label{def:aerp}
An ATPG-augmented random pattern $t=(\mathbf{p}_{a(t)},\mathbf{s}_t)$ consists of the PI part $\mathbf{p}_{a(t)}$, the PI vector that a sequential ATPG pattern applies (Sec.~\ref{sec:rpg}), and a state vector $\mathbf{s}_t$ produced by the on-chip PRNG in clock~$t$. It is applied without external scan shifting. The tester drives $\mathbf{p}_{a(t)}$ on the PIs, the PRNG drives $\mathbf{s}_t$ at the FF outputs, and the tester compares the POs and the observable TPs in the same clock.
\end{harpdefinition}

\section{Methodology}

\STAR~tests a circuit in two phases. In the random phase, it applies random patterns without scan shifting. The on-chip PRNG supplies the values at the FF outputs in place of scan-in. The responses are observed at the primary outputs (POs) and at observable test points (TPs), the outputs of XOR gates over low-observable nets, in place of scan-out. The primary inputs (PIs), which the tester drives in every clock anyway, carry values from ATPG. In the top-up phase, full-scan ATPG targets only the faults left undetected. \STARL~omits the TPs and observes only the POs (Sec.~\ref{sec:tpi}).

\begin{figure*}[!htbp]
    \centering

    % Left column: STAR toolflow
    \begin{minipage}[c]{0.48\textwidth}
    \begin{subfigure}{\columnwidth}
    \centering
        \centering
        \includegraphics[width=\linewidth]{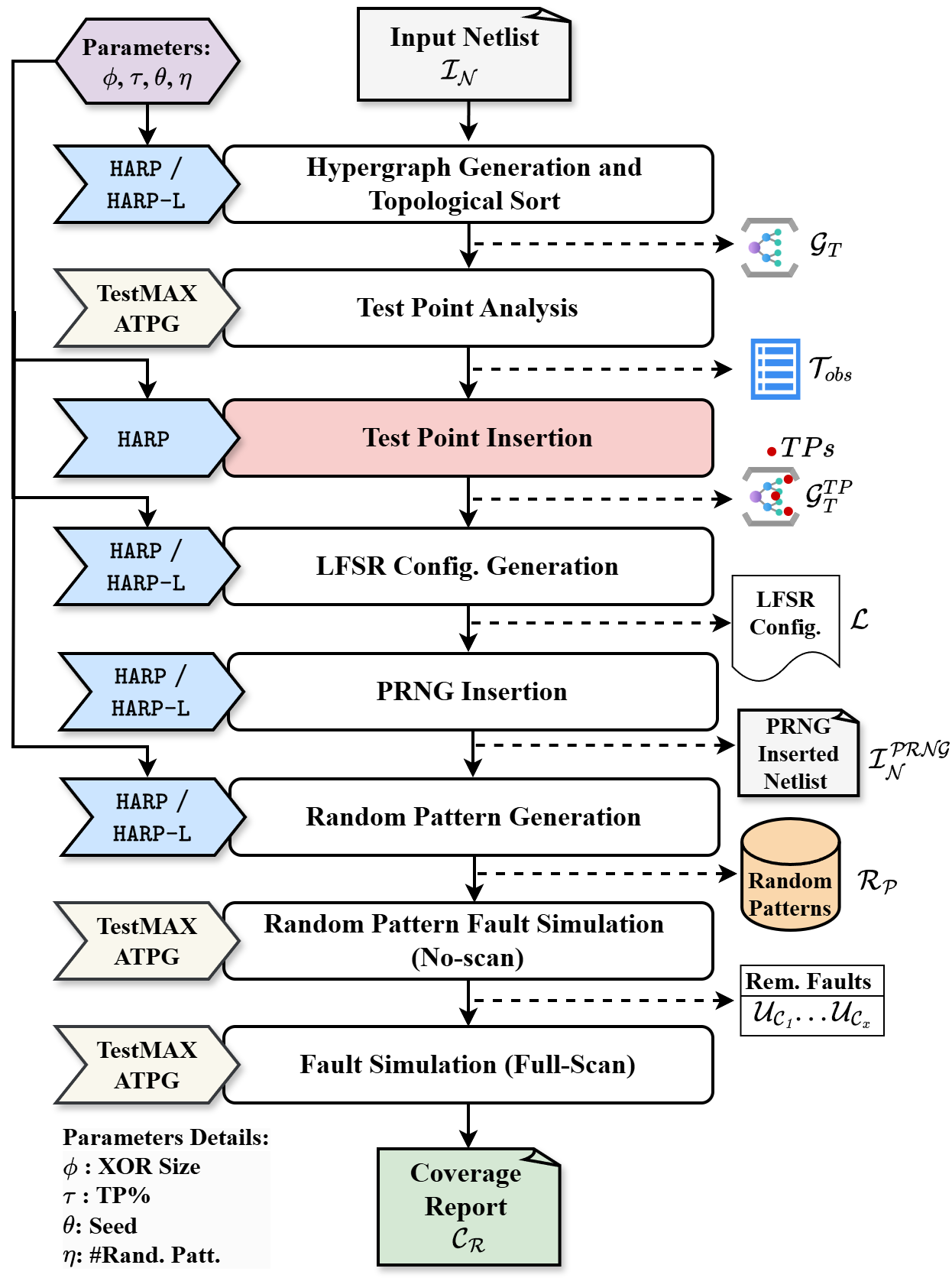}
        \caption{\STAR~framework and integration with EDA tools}
        \label{fig:Tool_Flow}
    \end{subfigure}
    \end{minipage}
    \hfill
    % Right column: Hardware architecture and test application
    \begin{minipage}[c]{0.51\textwidth}
        \centering
        \begin{subfigure}{\columnwidth}
        \centering
        \includegraphics[width=0.9\linewidth]{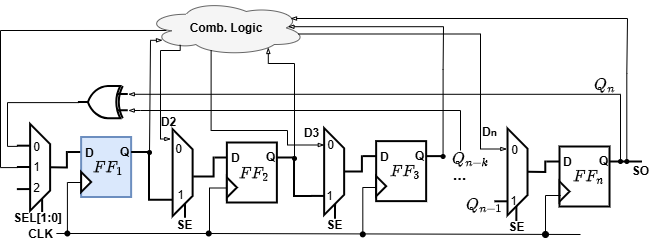}
        \caption{Hardware implementation of \STAR~using existing
        scan flip-flops (SFFs) as an on-chip PRNG}
        \label{fig:STAR1}
        \end{subfigure}
        
        \vspace{0.5em}
        
        \begin{subfigure}{\columnwidth}
        \centering
        \includegraphics[width=0.9\linewidth]{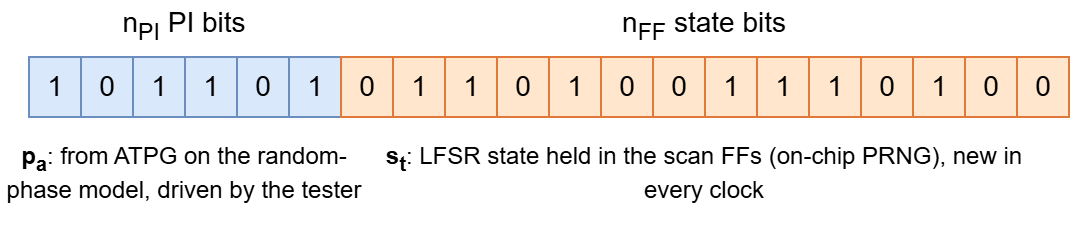}
        \caption{ATPG-augmented random pattern construction}
        \label{fig:harp-pattern}
        \end{subfigure}
        
        \vspace{0.5em}
        \begin{subfigure}{\columnwidth}
        \centering
        \includegraphics[width=0.95\linewidth]{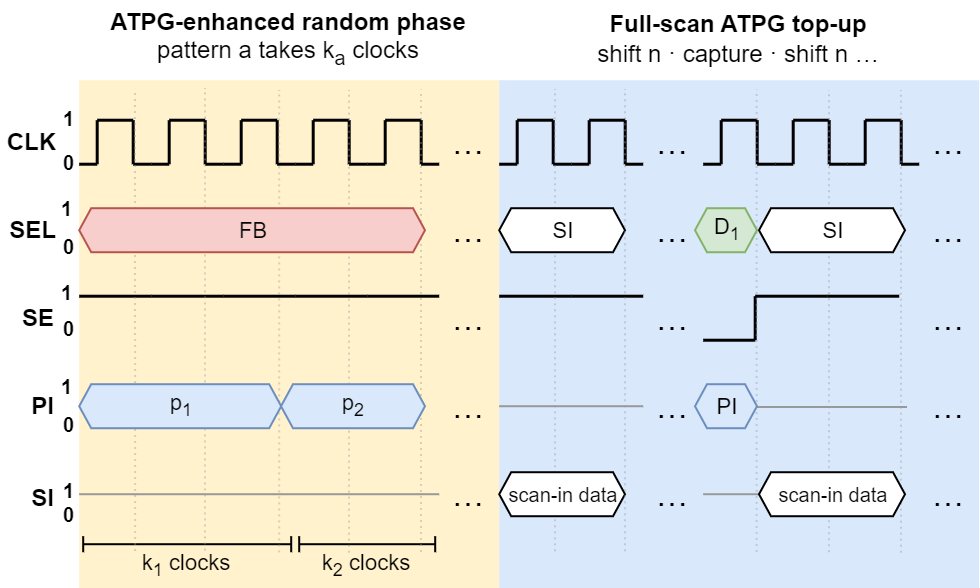}
        \caption{Test application of \STAR}
        \label{fig:test-app}
        \end{subfigure}
    \end{minipage}
    \caption{Overview of the proposed \STAR~framework:
    (a) integration of the \STAR~toolflow with commercial EDA-based test
    automation tools; (b) hardware architecture illustrating the reuse of
    existing scan flip-flops as an on-chip PRNG; (c) Construction of ATPG-augmented random pattern. Each pattern combines the PI part $\mathbf{p}_{a(t)}$, a no-scan ATPG pattern,
    with the state $\mathbf{s}_t$ from the on-chip PRNG; (d) \STAR~test application showing the random phase and full-scan top-up.}
    \label{fig:STAR_overview}
\end{figure*}

Fig. \ref{fig:Tool_Flow} depicts the proposed \STAR~methodology and its eight major stages. Algorithm \ref{algo:star} demonstrates the sequence of steps to generate the optimized test patterns for a given set of parameter values. A brief description of each major stage is as follows.

\subsection{ Hypergraph Generation and Topological Sort}
\STAR~parses the given input netlist $\mathcal{I_N}$ and generates hypergraph $\mathcal{G} = (\mathcal{V},\mathcal{E})$ such that $\mathcal{V}$ denotes the set of gates and $\mathcal{E}$ represents the interconnects between the gates. The automated toolflow generates the linear ordering of vertices such that for each pair of vertices $\{u-v\}$ with a directed edge, $u$ must come before $v$ in the ordering. This is done by topological sorting of the hypergraph $\mathcal{G}$ to ensure that the correct ordering of the vertices is maintained and the combinational loops are avoided. Hypergraph generation and topological sort are done to perform test point analysis.

\subsection{Test Point Analysis}
\label{sec:tpa} % label only

\STAR~performs Test point (TP) analysis on the full-scan design and stores in the list $\mathcal{T}_{obs}$. \STAR~leverages the testability analysis of a commercial DFT tool to identify the potential TPs. If the number of TPs is less than the required number calculated from the user parameter $\tau$, then \STAR~employs Sandia Controllability and Observability (SCOAP) \cite{scoap} analysis to calculate the \textit{CC} and \textit{Obs} values of each net of the design. Finally, a ranked list of TPs is generated based on the least observable points in the design.

\STAR~uses the full-scan design for this analysis because the TPs are observed in both phases (Sec.~\ref{sec:tpi}). Fault effects on the least observable nets of the full-scan design rarely reach a PO or an FF input, so these nets are hard to observe in the random phase and in the top-up alike. Nets whose fault effects reach FF inputs but rarely a PO are hard to observe only in the random phase, and their faults are left to the top-up.

\subsection{Test Point Insertion}
\label{sec:tpi} % label only

\STAR~inserts the TPs into the design using X(N)OR gates with the XOR\_size $\phi$ as specified in the parameter list. The outputs from these X(N)OR gates become directly observable, thus improving the testability of those nets. If $\phi$ and $\tau$ are not specified, \STAR~varies these parameters to identify optimal values of these parameters by exhaustively checking different combinations. For the lightweight implementation \STARL, this step is skipped to avoid additional resources required by observable outputs.

\begin{algorithm}[!htbp]
% \footnotesize
\caption{\STAR~Methodology}
\label{algo:star}
\DontPrintSemicolon
  \SetKwInOut{Input}{Input}
  \SetKwInOut{Output}{Output}
  \Input{Input Netlist ($\mathcal{I_N}$), Parameters \{$\tau,\phi,\eta,\theta$\}}
  \Output{Modified netlist ($\mathcal{I}^{PRNG}$), Coverage Report ($\mathcal{C_R}$)}

  $\mathcal{G}$ $\leftarrow$ \text{parse $\mathcal{I_N}$ and construct hypergraph $\mathcal{G} = \{\mathcal{V},\mathcal{E}\}$}\\
  $\mathcal{G}^T$ $\leftarrow$ \text{\textbf{topological\_sort} ($\mathcal{G}$)}\\
  $\mathcal{T}_{obs}$ $\leftarrow$ \textbf{TP\_analysis} ($\mathcal{G},\mathcal{G}_T$) \\
  \tcp{if not enough TPs}
        \If{$|\mathcal{T}_{obs}| < (\tau/100)\cdot|\mathcal{G}_{gates}|$} 
        {
            $\mathcal{T}^S_{obs}$ $\leftarrow$ \textbf{SCOAP\_analysis} ($\mathcal{G},\mathcal{G}_T$) \\
            $\mathcal{T}_{obs}$.\textit{append} ($\mathcal{T}^S_{obs}$) \\
        }
  $\mathcal{G}^{TP}_T \leftarrow \mathcal{G}_T$\\
  \tcp{TP Insertion (\STAR~only)}
  \If{$\tau$ $>0$}
  {
        $\mathcal{G}^{TP}_T \leftarrow$ \textbf{TP\_insert} ($\mathcal{G},\mathcal{G}_T,\mathcal{T}_{obs},\phi$)
  }
  \tcp{Common steps for \STAR~\&~\STARL}
  $\mathcal{L} \leftarrow$ \textbf{LFSR\_Config\_Gen} ($\mathcal{G}^{TP}_T,\theta$) \tcp*{taps, feedback, seed}
  $\mathcal{I}^{PRNG} \leftarrow$ \textbf{PRNG\_insert} ($\mathcal{G}^{TP}_T,\mathcal{L}$) \\
\tcp{ATPG-augmented random patterns}
% $\mathcal{M} \gets$ \textbf{Random\_Phase\_Model}($\mathcal{G}_T^{TP}$)\;
$\mathcal{A} \gets$ \textbf{ATPG\_Seq}($\mathcal{L}, \eta$) \tcp*{PI parts $\mathbf{p}_a$}
$\mathcal{R}_{\mathcal{P}} \gets$ \textbf{Random\_Pattern\_Gen}($\mathcal{A}, \mathcal{L}, \eta$)\;
$\mathcal{U}_{\mathcal{C}} \gets$ \textbf{Fault\_Simulation\_Rand}($\mathcal{R}_{\mathcal{P}}$)\;
$\mathcal{C}_{\mathcal{R}} \gets$ \textbf{Fault\_Simulation\_Full\_Scan}($\mathcal{I}^{PRNG}, \mathcal{U}_{\mathcal{C}}$)\;
\Return{$\mathcal{I}^{PRNG}, \mathcal{C}_{\mathcal{R}}$}
\end{algorithm}

\subsection{LFSR Configuration Generation}
\label{sec:lfsr}
\STAR~builds the PRNG from the existing scan flip-flops (SFFs), so its configuration depends only on the scan chain of $\mathcal{I_N}$. \STAR~reads the scan order $\text{FF}_1 \rightarrow \dots \rightarrow \text{FF}_n$ and the chain length $n$. It then selects an irreducible polynomial $p(x)=x^n+\sum_{k=1}^{n-1} c_k x^k+1$ of degree $n$ with the fewest terms (a trinomial when one exists, otherwise a pentanomial). Unlike primitivity, irreducibility can be tested for any $n$ without factoring $2^n-1$. Each term of $p(x)$ maps to a tap SFF: the constant term to $\text{FF}_n$, and each term $x^k$ with $c_k=1$ to $\text{FF}_{n-k}$. Finally, \STAR~derives a non-zero $n$-bit seed from the user parameter $\theta$ and simulates the LFSR from that seed to obtain the SFF states of every clock of the random phase, which random pattern generation (Sec.~\ref{sec:rpg}) uses.

\subsection{PRNG Insertion}
\label{sec:prng}
\STAR~inserts the PRNG into each scan chain according to $\mathcal{L}$, as shown in Fig.~\ref{fig:STAR1}. The 2:1 scan multiplexer of $\text{FF}_1$ is replaced with a 3:1 multiplexer whose inputs are the functional input $D_1$, the scan input SI, and the feedback, which is the XOR of the tap outputs; a select signal SEL chooses among them. All other SFFs keep their 2:1 scan multiplexer, selected by SE. The register thus operates in three modes: normal (SEL$\,{=}\,D_1$, SE$\,{=}\,0$), scan (SEL$\,{=}\,$SI, SE$\,{=}\,1$), and PRNG (SEL$\,{=}\,$feedback, SE$\,{=}\,1$), in which the chain advances as an LFSR every clock. This reuses the scan flip-flops as a pattern generator, as in BILBO~\cite{konemann1979bilbo}, but only the PRNG mode is added. With standard-cell SFFs, the 3:1 multiplexer is realized as a 2:1 multiplexer in front of the scan input of $\text{FF}_1$, so no functional path gains a gate (Sec.~\ref{sec:overhead}). For a chain with $t$ taps, the added hardware is this multiplexer and $t-1$ two-input XOR gates, independent of the chain length. \STAR~writes the modified netlist $\mathcal{I_N^{PRNG}}$ and verifies by simulation that its SFF states in PRNG mode match the sequence computed from $\mathcal{L}$.

\subsection{ATPG-augmented Random Pattern Generation}\label{sec:rpg}

\STAR~generates random patterns with a pseudo random number generator (PRNG) that reuses the existing scan flip-flops (SFFs) as a linear feedback shift register (LFSR), as illustrated in Fig.~\ref{fig:harp-pattern}. \STAR~derives the LFSR configuration (taps, feedback, and seed) from the netlist and the seed value $\theta$ in the parameter list, and inserts the PRNG into the netlist. The same LFSR is modeled in software for fault simulation. \STAR~combines the generated random patterns with ATPG patterns with the flexibility to control the number of patterns through the $\eta$ parameter and identifies the optimal number of random patterns by varying $\eta$ and selects the one that has the highest test cycle improvement.

\subsection{Random Pattern Fault Simulation}
\label{sec:rpfs} % label only
\STAR~integrates TestMax ATPG to perform fault simulation using the generated patterns $\mathcal{R_P}$ from the previous stage. The ATPG patterns are applied to the primary inputs, while random patterns are applied to FF outputs for random-pattern fault simulation with no\_scan mode. \STAR~curates the list of uncovered faults $\mathcal{U}_{\mathcal{C}_1} ... \mathcal{U}_{\mathcal{C}_x}$ which are passed to the next stage.

% \vspace{-1em}
\subsection{ATPG Fault Simulation}

For the uncovered faults, \STAR~utilizes full-scan ATPG and performs fault simulation using ATPG patterns that target random-resistant faults and achieve high test coverage (reaching 100\% in our evaluation) while keeping the total number of patterns low, as substantial coverage has already been achieved through random pattern simulation. \STAR~generates a final coverage report, showing a significant reduction in the number of patterns and test cycles.

\textit{Test application:} Fig.~\ref{fig:test-app} shows the control signals in the two phases. After the seed is shifted into the scan chain through SI in $n$ clocks (SEL\,=\,SI, SE\,=\,1), the tester sets SEL to the feedback (FB) with SE\,=\,1 for the random phase, so the scan chain advances as an LFSR in every clock and SI is unused. For the top-up, the tester switches SEL back to SI and applies the full-scan ATPG patterns, each pattern is shifted in over $n$ clocks (SEL\,=\,SI, SE\,=\,1), during which SI carries the scan data, and captured in one clock (SEL\,=\,$D_1$, SE\,=\,0).

\subsection{Pareto-Optimal Formulation}
Let $c\in[0,c_R]$ be the fault coverage of the ATPG-augmented random patterns, where $c_R$ is the highest coverage they reach, and let the ATPG patterns cover the faults they leave. The random patterns are applied in a fixed order, so a larger $c$ uses a longer prefix of the same sequence and leaves a subset of the faults to the ATPG patterns. Let $N_A(c)$ be the number of ATPG patterns and $T(c)=T_R(c)+T_A(c)$ the total test cycles of the random and the ATPG patterns. Every $c$ reaches the same final coverage, so the allocation is the bi-objective problem
\begin{equation}
\min_{c\in[0,c_R]}\ \bigl(N_A(c),\,T(c)\bigr),
\label{eq:moo}
\end{equation}
where $c_1$ dominates $c_2$ if it is no worse in both objectives and better in one. Let $c^{*}$ be the unique minimizer of $T$. If $N_A$ is non-increasing in $c$, every $c<c^{*}$ is dominated by $c^{*}$, as it has more test cycles and at least as many ATPG patterns, and no $c$ dominates $c^{*}$, as none has as few test cycles. Hence $c^{*}$ is Pareto-optimal, every $c>c^{*}$ has more test cycles and at most as many ATPG patterns, and moving the coverage of the random patterns away from $c^{*}$ in either direction increases the total test cycles. In a continuous model, an interior $c^{*}$ satisfies
\begin{equation}
T_R'(c^{*})=-T_A'(c^{*}),
\label{eq:foc}
\end{equation}
that is, the last coverage given to the random patterns costs as many test cycles as it saves in ATPG patterns. \STAR{} approximates $c^{*}$ by choosing the number of random patterns (Sec.~IV-C3).

\section{Experimental Results}
\vspace{-0.25em}

We have evaluated the efficacy of the proposed \STAR~framework on fifteen designs: eleven open-source designs from the ISCAS89\footnote{https://ddd.fit.cvut.cz/www/prj/Benchmarks/\label{iscas}}, ITC99\footnote{https://github.com/cad-polito-it/I99T\label{itc}}, and MIT-CEP\footnote{https://github.com/mit-ll/CEP\label{MIT}} benchmark suites, and four AI accelerators (4- and 8-layer MLP and CNN accelerators), with Skywater 130nm\footnote{https://github.com/google/skywater-pdk\label{skywater}} standard cell library for gate-level synthesis using Synopsys Design Compiler (V-2023.12-SP5). We set the operating clock frequency to 100 MHz as the synthesis constraint for overhead calculation. We used Synopsys TestMAX (V-2023.12-SP5) for SCOAP analysis, coverage analysis, ATPG pattern generation, and fault simulation. All experiments were run on a Red Hat Enterprise Linux Server 7.9 with an AMD Epyc 7713 64-core CPU and 1007.6 GiB RAM. Table \ref{tab:benchmarks} lists the benchmark design specifications and testability metrics. For a fair and scalable evaluation, we used the four largest ISCAS89 benchmarks, the five largest ITC99 benchmarks, and two MIT-CEP designs as the conventional designs.

\subsection{Baseline vs. \STAR~vs. \STARL}

\newcommand{\iscas}{\multirow{4}{*}{ISCAS89\footref{iscas}}} 
\newcommand{\itc}{\multirow{5}{*}{ITC99\footref{itc}}}
\newcommand{\mitcep}{\multirow{2}{*}{MIT\_CEP\footref{MIT}}} 

\begin{table*}[!t]
\centering
\caption{Design specifications and Testability (coverage, patterns, test cycles) metrics for the evaluation benchmarks}
\label{tab:benchmarks}
\resizebox{0.94\textwidth}{!}{%
\begin{tabular}{|c|c|c|c|c|c|c|c|c|c|c|c|c|c|}
\hline
\multicolumn{2}{|c|}{\multirow{2}{*}{\textbf{Design}}} & \multirow{2}{*}{\textbf{Source}} & \multicolumn{4}{c|}{\textbf{Gate Level Netlist}} & \multicolumn{4}{c|}{\cellcolor[HTML]{B5E5E8}\textbf{Baseline}\blzs} & \multicolumn{3}{c|}{\cellcolor[HTML]{E6E6FA}\textbf{Baseline-L}\blzs} \\ \cline{4-14}
\multicolumn{2}{|c|}{} &  & \#PIs & \#POs & \#FFs & \#Gates & \textbf{ObsTP} & \textbf{Rand. Patt. Cov.(\%)} & \#patterns & Test Cycles & \textbf{Rand. Patt. Cov.(\%)} & \#patterns & Test Cycles \\ \hline

% ---------------- Conventional Designs ----------------
\multirow{11}{*}{\rotatebox[origin=c]{90}{\textbf{Conventional Designs}}}
 & s13207  & \iscas  & 68  & 153 & 625   & 2,315  & 46    & 30.87\% & 332   & 208,981    & 10.27\% & 451    & 283,690    \\ \cline{2-2} \cline{4-14}
 & s15850  &         & 83  & 151 & 513   & 2,721  & 54    & 42.35\% & 387   & 200,010    & 18.40\% & 539    & 278,612    \\ \cline{2-2} \cline{4-14}
 & s38584  &         & 44  & 305 & 1,275 & 7,950  & 159   & 38.69\% & 678   & 867,551    & 12.51\% & 847    & 1,083,588  \\ \cline{2-2} \cline{4-14}
 & s38417  &         & 32  & 107 & 1,564 & 7,617  & 152   & 28.43\% & 564   & 885,206    & 10.65\% & 1,151  & 1,805,125  \\ \cline{2-14}
 & b17     & \itc    & 41  & 97  & 1,322 & 11,700 & 234   & 22.28\% & 2,231 & 2,957,119  & 8.67\%  & 2,921  & 3,871,645  \\ \cline{2-2} \cline{4-14}
 & b18     &         & 40  & 24  & 3,030 & 34,458 & 689   & 23.20\% & 5,275 & 16,001,728 & 8.36\%  & 6,250  & 18,959,199 \\ \cline{2-2} \cline{4-14}
 & b19     &         & 49  & 31  & 6,062 & 63,187 & 1,264 & 25.33\% & 9,813 & 59,521,202 & 9.24\%  & 11,949 & 72,476,567 \\ \cline{2-2} \cline{4-14}
 & b20     &         & 36  & 23  & 430   & 4,838  & 97    & 50.58\% & 537   & 232,886    & 19.65\% & 1,064  & 461,140    \\ \cline{2-2} \cline{4-14}
 & b22     &         & 36  & 23  & 613   & 7,337  & 147   & 45.72\% & 803   & 495,206    & 17.39\% & 1,501  & 925,226    \\ \cline{2-14}
 & md5     & \mitcep & 518 & 130 & 269   & 6,340  & 127   & 32.67\% & 296   & 80,574     & 10.54\% & 315    & 85,948     \\ \cline{2-2} \cline{4-14}
 & sha256  &         & 518 & 258 & 1,040 & 7,085  & 142   & 39.52\% & 187   & 195,997    & 13.02\% & 228    & 238,843    \\ \hline

% ---------------- AI Accelerators ----------------
\multirow{4}{*}{\rotatebox[origin=c]{90}{\begin{tabular}{@{}c@{}}\textbf{AI}\\\textbf{Accel.}\end{tabular}}}
 & 4L MLP  & \multirow{4}{*}{\begin{tabular}{@{}c@{}}Custom-\\Designed\end{tabular}} & 626 & 6 & 25,966 & 97,716  & 1,954 & 24.87\% & 12,012 & 317,702,015 & 9.19\%  & 12,193 & 320,587,301 \\ \cline{2-2} \cline{4-14}
 & 8L MLP  &  & 768 & 5 & 41,522 & 165,308 & 3,306 & 30.61\% & 17,336 & 727,185,796 & 13.28\% & 17,402 & 728,639,171 \\ \cline{2-2} \cline{4-14}
 & 4L CNN  &  & 660 & 6 & 25,619 & 117,976 & 2,360 & 27.08\% & 8,112  & 210,407,860 & 12.22\% & 8,444  & 239,248,897 \\ \cline{2-2} \cline{4-14}
 & 8L CNN  &  & 798 & 5 & 31,476 & 443,119 & 8,862 & 25.47\% & 18,426 & 590,536,970 & 9.31\%  & 18,728 & 595,299,365 \\ \hline

\multicolumn{2}{|c|}{\textbf{Average}} &  & \textbf{288} & \textbf{88} & \textbf{9,422} & \textbf{65,311} & \textbf{1,306} & \textbf{32.51\%} & \textbf{5,133} & \textbf{128,498,607} & \textbf{12.18\%} & \textbf{5,599} & \textbf{132,282,954} \\ \hline
\end{tabular}%

}
\scriptsize
\\
\blzs \textbf{Baseline} has Observable Test Points (ObsTP) 2\% of total gates; \textbf{Baseline-L} has no ObsTP for fair comparison.
\vspace{-0.5em}
\end{table*}

\begin{table*}[!t]
\centering
\caption{Improved test efficiency (patterns and test cycles) using \STAR~and~\STARL~along with PRNG overhead}
\label{tab:star_and_starlite_simplified}
\resizebox{0.99\textwidth}{!}{%
\begin{tabular}{|c|c|ccccc|ccccc|c|}
\hline
\multicolumn{2}{|c|}{\multirow{3}{*}{\textbf{Design}}} &
\multicolumn{5}{c|}{\cellcolor[HTML]{B5E5E8}\textbf{\STAR}} &
\multicolumn{5}{c|}{\cellcolor[HTML]{E6E6FA}\textbf{\STARL}} &
\cellcolor[HTML]{E8B5B5}\textbf{PRNG}\btds \\ \cline{3-12}
\multicolumn{2}{|c|}{}
 & \begin{tabular}[c]{@{}c@{}}\textbf{Rand. Patt.}\\\textbf{Cov. (\%)}\end{tabular}
 & \begin{tabular}[c]{@{}c@{}}\textbf{\#Total}\\\textbf{Faults}\end{tabular}
 & \begin{tabular}[c]{@{}c@{}}\textbf{Patt. Red.}\bstars\\\textbf{(\%)}\end{tabular}
 & \begin{tabular}[c]{@{}c@{}}\textbf{Cycle Impv.}\bstars\\\textbf{(\%)}\end{tabular}
 & \begin{tabular}[c]{@{}c@{}}\textbf{Final Cov.}\btrs\\\textbf{(\%)}\end{tabular}
 & \begin{tabular}[c]{@{}c@{}}\textbf{Rand. Patt.}\\\textbf{Cov. (\%)}\end{tabular}
 & \begin{tabular}[c]{@{}c@{}}\textbf{\#Total}\\\textbf{Faults}\end{tabular}
 & \begin{tabular}[c]{@{}c@{}}\textbf{Patt. Red.}\bstars\\\textbf{(\%)}\end{tabular}
 & \begin{tabular}[c]{@{}c@{}}\textbf{Cycle Impv.}\bstars\\\textbf{(\%)}\end{tabular}
 & \begin{tabular}[c]{@{}c@{}}\textbf{Final Cov.}\btrs\\\textbf{(\%)}\end{tabular}
 & \textbf{Area overhead} \\ \hline

% ---------------- Normal Designs ----------------
\multirow{11}{*}{\rotatebox[origin=c]{90}{\textbf{Conventional Designs}}}
 & s13207 & 80.83\% & 15,402  & 39.16\% & 27.84\% & 100.00\% & 61.57\% & 14,182  & 37.03\% & 31.44\% & 100.00\% & 0.080\% \\ \cline{2-13}
 & s15850 & 92.01\% & 18,494  & 54.52\% & 45.21\% & 100.00\% & 73.34\% & 17,082  & 32.28\% & 25.16\% & 100.00\% & 0.085\% \\ \cline{2-13}
  & s38584 & 95.25\% & 55,792  & 43.36\% & 37.53\% & 100.00\% & 72.99\% & 52,005  & 22.20\% & 16.80\% & 100.00\% & 0.059\% \\ \cline{2-13}
 & s38417 & 93.26\% & 51,297  & 35.28\% & 29.38\% & 100.00\% & 48.75\% & 48,220  & 19.37\% & 14.05\% & 100.00\% & 0.029\% \\ \cline{2-13}
  & b17    & 80.91\% & 93,286  & 25.06\% & 21.74\% & 100.00\% & 48.62\% & 88,522  & 14.76\% & 10.17\% & 100.00\% & 0.048\% \\ \cline{2-13}
 & b18    & 85.62\% & 268,024 & 24.55\% & 19.81\% & 100.00\% & 30.79\% & 254,122 & 13.95\% & 9.49\%  & 100.00\% & 0.018\% \\ \cline{2-13}
 & b19    & 80.91\% & 507,466 & 27.39\% & 21.85\% & 100.00\% & 27.63\% & 481,233 & 16.30\% & 12.23\% & 100.00\% & 0.009\% \\ \cline{2-13}
  & b20    & 95.41\% & 48,228  & 35.57\% & 29.21\% & 100.00\% & 65.64\% & 45,748  & 20.11\% & 15.09\% & 100.00\% & 0.128\% \\ \cline{2-13}
 & b22    & 94.35\% & 71,286  & 28.52\% & 22.85\% & 100.00\% & 65.25\% & 67,660  & 17.59\% & 12.95\% & 100.00\% & 0.086\% \\ \cline{2-13}
 & md5 & 87.59\% & 53,768  & 31.08\% & 26.33\% & 100.00\% & 72.78\% & 50,756  & 19.37\% & 15.83\% & 100.00\% & 0.122\% \\ \cline{2-13}
 & sha256    & 89.32\% & 50,958  & 25.67\% & 22.12\% & 100.00\% & 76.53\% & 48,365  & 17.11\% & 11.62\% & 100.00\% & 0.070\% \\ \hline

% ---------------- AI Accelerators ----------------
\multirow{4}{*}{\rotatebox[origin=c]{90}{\begin{tabular}{@{}c@{}}\textbf{AI}\\\textbf{Accel.}\end{tabular}}}
 & 4L MLP & 90.33\% & 664,892   & 34.04\% & 30.22\% & 100.00\% & 25.31\% & 630,418   & 22.82\% & 18.15\% & 100.00\% & 0.002\% \\ \cline{2-13}
 & 8L MLP & 93.46\% & 1,133,496 & 35.22\% & 31.43\% & 100.00\% & 27.87\% & 1,075,862 & 23.21\% & 19.76\% & 100.00\% & 0.002\% \\ \cline{2-13}
 & 4L CNN & 90.03\% & 799,936   & 29.67\% & 24.53\% & 100.00\% & 24.34\% & 759,184   & 21.41\% & 16.84\% & 100.00\% & 0.003\% \\ \cline{2-13}
 & 8L CNN & 91.65\% & 2,952,181 & 32.24\% & 26.97\% & 100.00\% & 26.35\% & 2,804,637 & 23.54\% & 18.02\% & 100.00\% & 0.001\% \\ \hline

\multicolumn{2}{|c|}{\textbf{Avg.}} & \textbf{89.40\%} & \textbf{452,300} & \textbf{33.42\%} & \textbf{27.80\%} & \textbf{100.00\%} &
\textbf{49.85\%} & \textbf{429,200} & \textbf{21.40\%} & \textbf{16.51\%} & \textbf{100.00\%} & \textbf{0.049\%} \\ \hline

\end{tabular}}
\scriptsize
\raggedright \\
\btds \textbf{PRNG Overhead} : Area overhead of the on-chip PRNG used by \textbf{\STAR}, relative to the full-scan design area.\\
\bstars \textbf{Patt. Red. \& Cycle Impv.} : Pattern reduction and test cycle improvement is compared to \textbf{Baseline} and \textbf{Baseline-L}.\\
\btrs \textbf{Final Cov.} : Final coverage is the coverage for the remaining faults using ATPG patterns for both \textbf{\STAR} and \textbf{\STARL}.
 \vspace{-1.25em}
\end{table*}

For a fair comparison, \STAR~uses a baseline with the same number of inserted TPs, while \STARL~uses a baseline without TPs.  The total number of faults, random patterns, and 100\% test coverage (Cov\%) are identical for \STAR, \STARL, and their baselines across all benchmarks. Table~\ref{tab:star_and_starlite_simplified} shows that both \STAR~and \STARL~significantly reduce test patterns and test cycles, with best results at $\tau = 2$, $\phi = 4$, $\eta = 2$, and $\theta = 42$. For \STAR, average random pattern coverage is 89.40\% versus 32.51\% for its baseline, yielding 33.42\% fewer ATPG patterns and 27.80\% fewer test cycles. This gain comes from ATPG-augmented on-chip random pattern generation, despite identical random pattern counts and TP insertion in \STAR~and its baseline. Test cycle reduction does not scale linearly with pattern reduction because ATPG-augmented random pattern fault simulation requires extra cycles, ATPG patterns are applied via the ATE and CUT responses are compared at the tester. For \STARL, average random pattern coverage is 49.85\% versus 12.18\% for its baseline, leading to a 21.40\% reduction in ATPG patterns and 16.51\% in test cycles. The smaller gains compared to \STAR~stem from the lack of observable TPs in \STARL. Overall, \STAR~achieves 39, 12, and 11 percentage points higher random pattern coverage, ATPG pattern reduction, and test cycle reduction, respectively, than \STARL. The gains hold on the AI accelerators, although their baseline random pattern coverage is lower than that of the conventional designs (27.01\% vs. 34.51\%), \STAR~raises it to 91.37\% and reduces ATPG patterns by 32.79\% and test cycles by 28.29\%, on par with the conventional designs (33.65\% and 27.62\%), and \STARL~achieves larger reductions on them (22.75\% and 18.19\%) than on the conventional designs (20.92\% and 15.89\%).

\FloatBarrier

\subsection{PRNG Overhead Analysis}
\label{sec:overhead}
\STAR~builds the PRNG from the existing scan FFs (Sec.~\ref{sec:prng}), so it needs no separate pattern generator or phase shifter. The only added hardware is the LFSR feedback logic, the XOR gates that implement the feedback polynomial and the selection logic that applies the feedback in PRNG mode. Its size is set by the number of taps of the polynomial, not by the number of FFs. Table~\ref{tab:star_and_starlite_simplified} reports this overhead relative to the full-scan design area. The average overhead is 0.049\%, at most 0.128\% (b20) for the conventional designs and at most 0.003\% for the AI accelerators, where the fixed PRNG cost is spread over far more FFs and gates. The PRNG adds no gate to any functional path, since its multiplexer drives only the scan input of FF$_1$. Its only effect on functional timing is that each of the two or four-tap FFs drives one more XOR gate input.

\begin{figure*}[t]
\centering

\begin{subfigure}{0.48\textwidth}
    \centering
    \includegraphics[width=\linewidth]{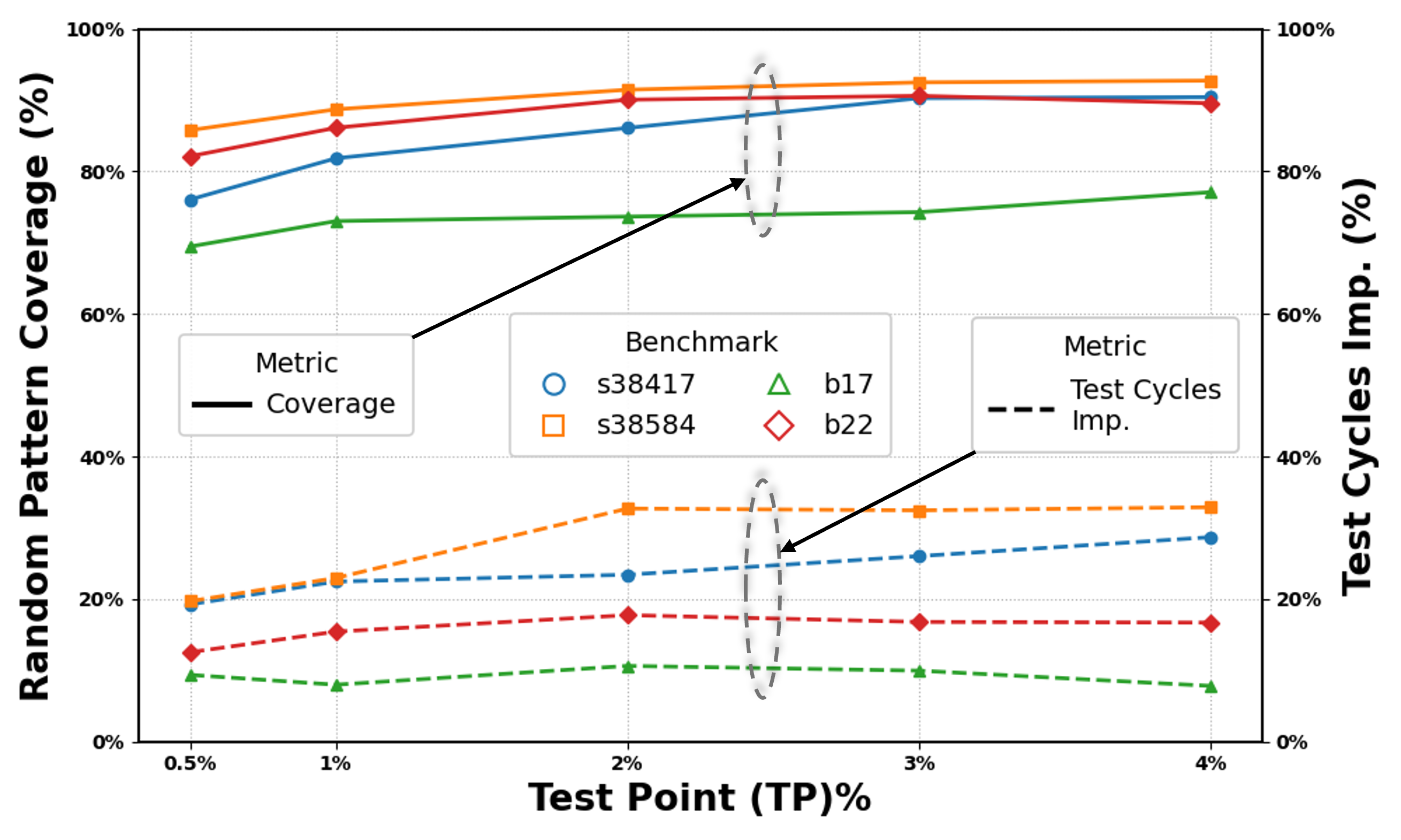}
    \caption{Effect of the number of observable test points.}
    \label{fig:TP}
\end{subfigure}
\hfill
\begin{subfigure}{0.48\textwidth}
    \centering
    \includegraphics[width=\linewidth]{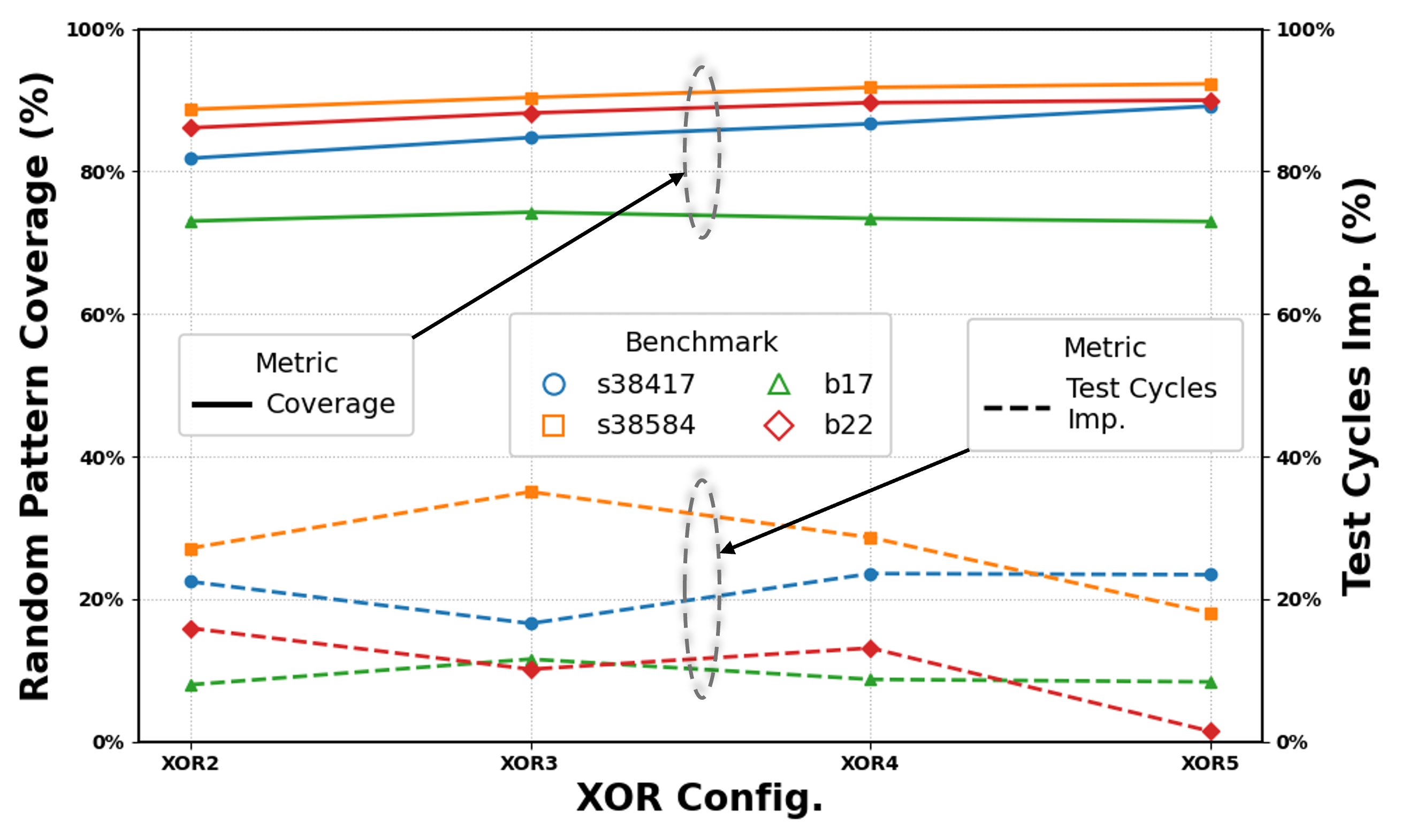}
    \caption{Effect of XOR-ed observable test points.}
    \label{fig:XOR}
\end{subfigure}

\vspace{0.5em}

\begin{subfigure}{0.48\textwidth}
    \centering
    \includegraphics[width=\linewidth]{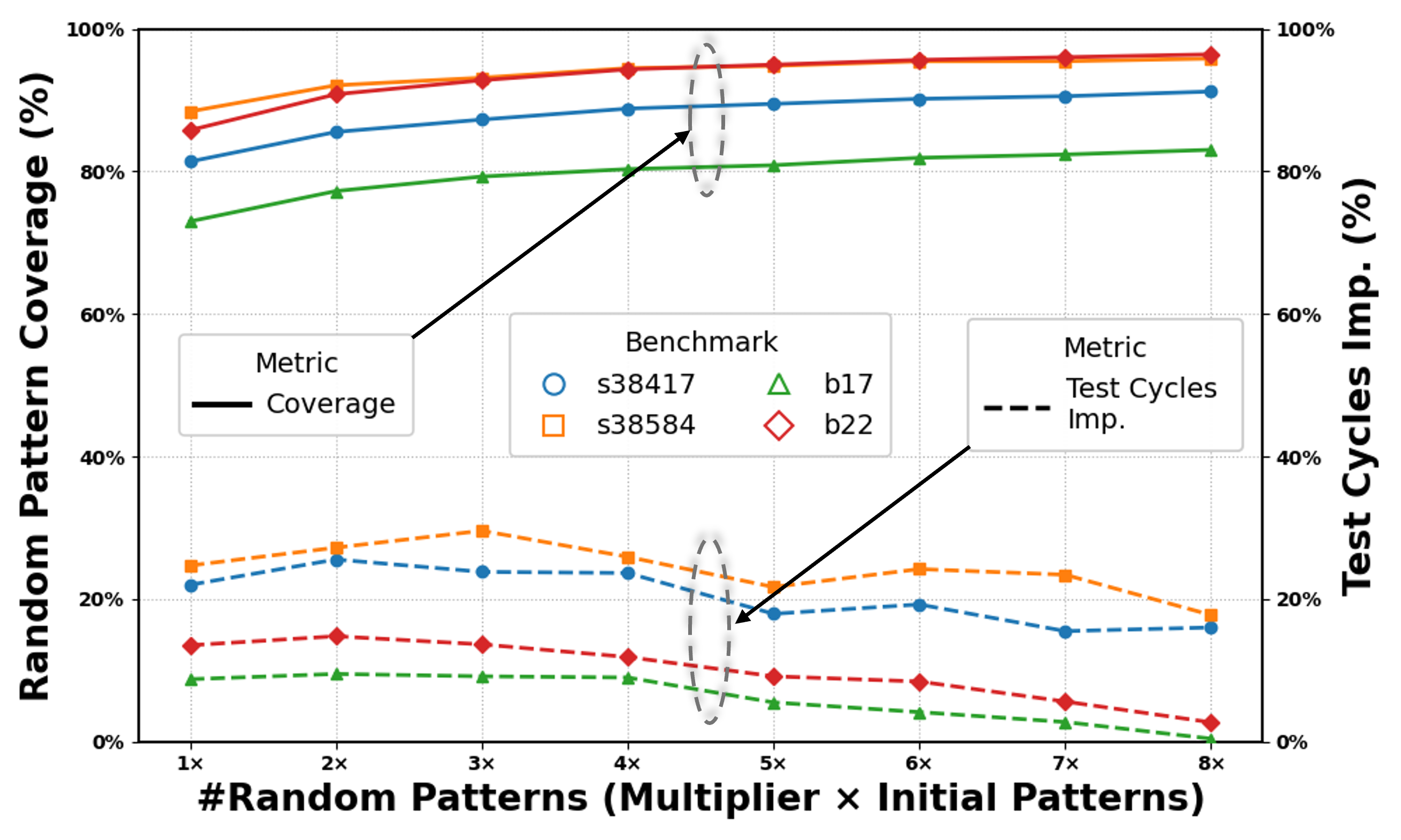}
    \caption{Effect of random pattern variation.}
    \label{fig:NR}
\end{subfigure}
\hfill
\begin{subfigure}{0.48\textwidth}
    \centering
    \includegraphics[width=\linewidth]{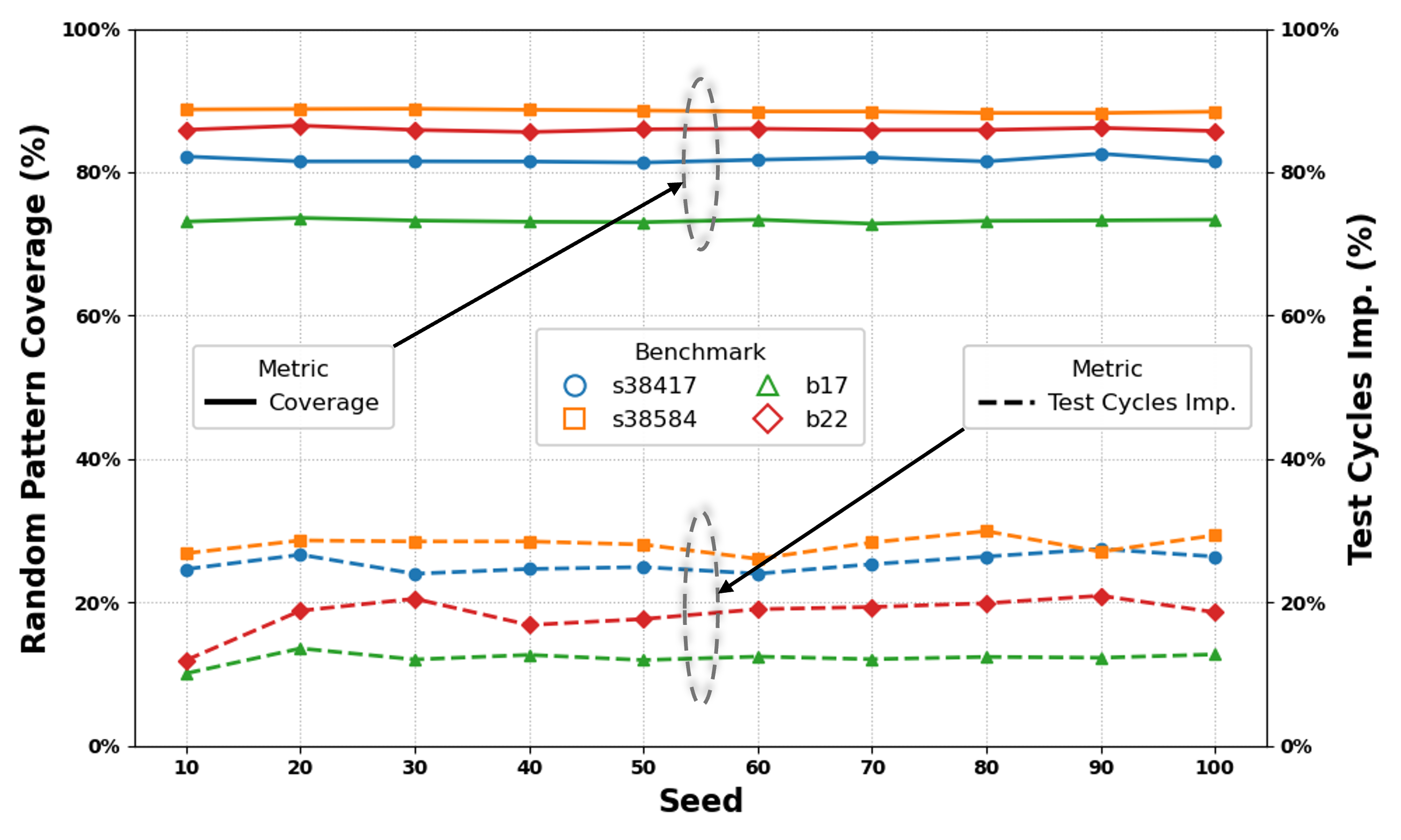}
    \caption{Effect of PRNG seed variation.}
    \label{fig:Seed}
\end{subfigure}
\caption{Impact of different design and configuration parameters on
random-pattern fault coverage and test-cycle requirements: (a) with increasing number of observable test points; (b) with variation in the number of XOR-ed observable test points; (c) variation in random pattern configurations; and (d) variation in PRNG initialization seeds.}
\label{fig:parameter_analysis}

% \vspace{-1em}
\end{figure*}

\subsection{Performance Analysis }
Default and lowest parameters: $\tau = 1$, $\phi = 2$, $\eta = 1$, $\theta = 42$.

\subsubsection{Test Point (TP)\% Variation}
We analyzed the performance by varying the TP\% ($\tau$) from 0.5\% to 4\%, aiming to comprehend how increasing test points impacts test efficiency. Fig. \ref{fig:TP} shows that increasing the TP\% contributes to reducing the number of test patterns, implying the reduction in the number of test cycles needed without impacting the fault coverage for two ISCAS89 and two ITC99 benchmarks. However, this reduction in test patterns comes at the cost of increased area overhead. In particular, we observed that beyond 2\% TP, further increases in TP\% results in saturation in terms of percentage of pattern improvement. This highlights a trade-off between ATPG patterns/test-cycle improvement and area overhead.

\subsubsection{Variation in number of XOR-ed Observable Points}
By varying the input size of XOR gates ($\phi$) from 2 to 5, we analyzed the performance in terms of test efficiency. As the input size grows, we can include more low-observable nets in the XOR inputs, which results in a reduced number of test patterns and test cycles, as shown in Fig. \ref{fig:XOR}. However, the larger input size increases the area overhead, requiring the designer to consider the tradeoff between pattern reduction and area overhead. We found that XOR with $4 \times 1$ size provides the best overall improvement, and further increases in input size result in saturation for pattern reduction. 

\subsubsection{Variation in number of random patterns}
We compared the fault coverage by varying the number of random test patterns ($\eta$) with a multiple of initial patterns. \STAR~leverages the TestMax tool for initial ATPG patterns that will be applied at PI and generates random patterns using the on-chip PRNG, which are applied as FF outputs. Figure \ref{fig:NR} illustrates the test coverages achieved for varying random patterns for four different-sized benchmarks, with two from ISCAS89 and two from ITC99. We observed a significant improvement in coverage as the number of patterns increased, while the number of test cycles improved for the 2x-3x range, but results in diminishing returns after that.

\subsubsection{Seed Variation }
We also varied the seed ($\theta$) to observe the impact of different values of $\theta$ on random pattern coverage and test cycles improvement. The random pattern coverage remained almost the same for different seeds (varying just by 1-3\%), which implies no dependency on seeds. Moreover, test cycle improvement does not vary much for different seed values. Very few hard-to-detect faults were covered by the random patterns due to seed variation. Fig. \ref{fig:Seed} shows the variation in random pattern coverage and test cycles improvement due to seed variation.

\section{Discussion}

\subsection{Practical Implementation Challenges}

Adoption of \STAR~requires addressing several practical implementation challenges, like routing congestion, critical path impact, and verification complexity. While the PRNG feedback logic may minimally increase routing demand, its localized modifications minimize global routing impact. The current \STAR~implementation introduces TPs through combinational logic, resulting in negligible impact on critical path delay. Besides, TP selection can be made delay-aware, which will be a subject of our future investigation.

\subsection{Extension of \STAR}

The proposed framework enhances test efficiency in chiplet-based 3D ICs, where high-density I/O and complex interconnects increase test time and complexity. The framework naturally extends to transition fault testing, as transition patterns are ATPG-generated; thus, \STAR~can incorporate them without fundamental changes. Furthermore, test compression techniques can be applied on top of \STAR~to further reduce test data volume and tester bandwidth. Since \STAR~already reduces deterministic ATPG patterns, combining it with compression yields additional gains in test storage and application time. \STAR~can also be combined with scan instrumentation techniques~\cite{11219768} to further enhance efficiency, and integrated with scan protection techniques to improve scan chain security while maintaining overall test performance.

\section{Conclusion} 

We have presented \STAR, a hybrid test generation framework that improves test efficiency by judiciously using ATPG-augmented on-chip random patterns followed by ATPG patterns with scan. \STAR~leverages on-chip PRNG to produce and apply random patterns at the flip-flop outputs. We show that by inserting observable test points at strategic locations (guided by a testability metric), we can achieve very high (average 89.40\%) structural test coverage. The remaining random-resistant faults are then efficiently covered by the ATPG tool. \STAR~is integrated with the commercial ATPG and DFT toolflows and is scalable for large designs including AI accelerators. The results exhibit significant improvement in test pattern count as well as test time, potentially leading to large savings in test cost.

\bibliographystyle{IEEEtran}
\bibliography{IEEEabrv,references}

\end{document}